# Effective Parallel Discrete Event Simulation on NUMA Machines through Ubiquitous Simulation-Object State

Francesco Quaglia
DICII - University of Rome Tor Vergata
francesco.quaglia@uniroma2.it

**Abstract**

One of the characteristics of modern multiprocessor machines is Non-Uniform-Memory-Access (NUMA). It has been integrated in the chipset in order to enable scalability of memory accesses by different CPUs to different RAM zones, in particular the NUMA-local ones. At the same time, NUMA-remote zones of memory are accessed with higher latency and imposing higher traffic on the interconnection network across memory components. We face this problem in the context of Parallel Discrete Event Simulation (PDES) by proposing a ubiquity-based solution where the state of any simulation object is present at any time instant in all (or multiple) NUMA-nodes. It can therefore be accessed by the CPU running a worker thread of the PDES engine exploiting NUMA locality. Our solution provides the support for managing the object-state replicas transparently via instrumentation and operating system services. Also, it allows the exploitation of the natural read-intensiveness of real-world workloads for making the cost to update the state replicas negligible. Our solution addresses the core problem related to the impossibility of optimizing (either statically or dynamically) the placement of simulation objects (their states) on the different NUMA-nodes. This is typical in scenarios of non-isotropic variable workloads along the simulation time axis. We integrated our NUMA-ubiquity proposal in the open source PARSIR (PARallel SImulation Runner) platform, which has been recently developed for effectively running PDES on top of shared-memory multiprocessor machines and Posix/Linux operating systems.

## 1 Introduction

*Context.* Non-Uniform Memory Access (NUMA) multiprocessor machines [28] have become pervasive in modern computing systems due to their scalability. However, the non-uniformity in memory access times inherent to NUMA architectures presents significant challenges for achieving optimal performance, particularly at the exascale level.

At the heart of the NUMA challenge lies the fact that memory access times vary depending on the distance between the processor and the memory module [24]. In NUMA systems, each processor is connected to a subset of the available memory modules, and the access to local memory—the local NUMA-node—is faster than the access to remote memory—located on a remote NUMA-node. This non-uniformity introduces latency and bandwidth issues, which can severely impact application performance if not properly managed. Moreover, NUMA optimization is not only crucial for raw performance but also for scalability, since supporting memory access from the CPU mostly to the local NUMA-node enables reducing the memory interconnection traffic.

In this article, we tackle these aspects for the case of Parallel Discrete Event Simulation (PDES) [16] run on top of a NUMA platform. More specifically, our solution addresses the memory access latency within an individual machine that offers the NUMA model. We note that such target, namely NUMA-oriented optimization in the PDES area, has been recognized to be extremely important [58], in particular for the effective exploitation of the tight integration among cores on the same chip. Hence, solutions that cope with this problem can have a relevant impact, also considering that they can form a basis likely exploitable when relying on a PDES platform deployed on top of a cluster composed of multiple NUMA machines.

*Baseline Technical Aspects.* When we deploy a PDES system on top of a NUMA machine, the simulation model is partitioned into multiple simulation objects, which are processed concurrently by different worker threads running on different CPUs. However, the whole RAM memory is accessible by any thread running on any CPU. Given the dynamism in the generation and occurrence of simulation events at the different objects along the simulation timeline, and the possibility of dynamic changes in the actual load of events destined to each object, pre-partitioning the set of simulation objects across the CPUs—together with proper allocation of the objects on the NUMA-nodes—does not represent a universal solution for scalability and performance. In fact, depending on event-load variations, literature studies discuss how the objects should be dynamically redistributed among the CPUs of the underlying computing platform [54, 20, 43, 19, 57, 5, 60, 6, 17, 36] in order to better share their workload. In NUMA platforms, doing the redistribution by simply enabling one CPU—in particular the worker thread running on it—to process events for objects which have been located on a far NUMA-node appears to provide limited benefits. In fact, it leads to cache-miss latency degradation—given that a miss served through the access to a far NUMA-node requires much more CPU-cycles—and higher traffic at the NUMA interconnection level, which represents a barrier for scalability.

We also note that PDES systems where the simulation objects are clustered for their explicit [39] or implicit [58] (e.g., first-touch based) allocation on an individual NUMA-node depending on their expected interactions—such as for models with small-world connectivity patterns—and are processed by threads—or classical ranks—that are hosted by CPUs on the same NUMA-node, do not really address the aforementioned problem. In fact, they do not offer direct support for access optimization in NUMA systems in the context of unpredictable workloads and unpredictable load balancing (if any) outcomes.

Looking at the literature dealing with dynamic load balancing of PDES on top of NUMA architectures, a few solutions [32, 30] have devised techniques that include the dynamic migration of simulation objects across different NUMA-nodes—as it can occur when they are reassigned to some worker thread running on a different CPU. However, these solutions essentially pay NUMA migration costs along the critical path of the execution of threads—since the operating system services for migrating logical pages between different NUMA-nodes only support synchronous migration when the corresponding system call is invoked—this is the case of the `move_pages(...)` system call offered by Posix systems like Linux [1]. Frequent rebalance has therefore high costs, which increase the difficulty in fighting extremely dynamic workloads. In any case, such cost can become non-negligible also when employing less frequent NUMA rebalance, in particular when working with large simulation-object states.

*Innovation Details From Our Proposal.* In this article we fully change our perspective, and provide a solution where each simulation object is ubiquitously placed on the NUMA platform, hence actually residing in all (or a subset) of its NUMA-nodes. At the same time an update carried out by the simulation software on a variable belonging to the state of the simulation object is transparently applied to all the replicas of the object. The application programmer is therefore not requested to handle the replication mechanism, which bases its multiple updates to the object-state replicas on a transparent software instrumentation technique. The same is true for any read operation of the simulation software from the state of the object, which is fully transparently redirected to the replica placed on the local NUMA-node via lightweight operating system mechanisms that—upon the reassignment of an object to a given thread/CPU on a remote NUMA-node—simply operate a manipulation of the page table content. Hence, reading the object state from the local NUMA-node does not need running any additional machine instruction, since the support for this type of activity is offered by the setup our solution puts in place at the level of the memory management service offered by the kernel of the operating system—in particular Linux.

Overall, our solution provides close to zero-cost support for read access to the object replica kept by the local

NUMA-node where the thread accessing the object is running. At the same time, we spend a cost for replicating the updates of the object state on the different NUMA-nodes. However, for most application contexts (see, e.g., [52]), including the context of simulation with realistic models, threads' interaction with memory is predominantly read-oriented, making memory writes (updates) a more limited part of the interaction between the thread execution flow and the memory hierarchy. This makes the expected cost for managing the replica updates absolutely negligible with respect to the advantages offered thanks to reading exclusively from the local NUMA-node when the object state is accessed. This takes place with no virtual-page move between NUMA-nodes and, as said before, with no additional instruction to be executed at the application-code level for handling the memory read operations.

As the reader may note, our solution relies on trading-off time (performance) and space (memory usage), since the state of an object resides in memory via replication on the NUMA-nodes. However, high memory demand in PDES is a well-known and accepted aspect, especially when considering that PDES systems running with an optimistic synchronization protocol [21, 11, 2, 49, 33] keep at any given time multiple checkpoints of the state of any object, which likely leads the memory request to raise much more than what is requested by our solution. Such memory demand is typically high even considering solutions that tend to decrease the memory usage of the optimistic synchronization support by managing object states via incremental checkpointing [35, 45, 26, 34, 29, 59, 27, 46, 48] and/or reverse computing [51, 50, 10, 8]. This is because the buffers of speculatively processed events need to be retained until their commitment.

Still concerning memory usage, our NUMA-ubiquity architecture could be configured to have an object replicated on a subset of NUMA-nodes, providing a means for controlling memory demands, while still offering the possibility to redistribute the objects to threads with advantages in terms of memory access latency.

The instance of our solution has been designed and implemented for Linux and x86-64 processors, and is suited for application software developed using the C programming language, even though the architecture we have devised can be ported to any operating system and to processors offering a different ISA. Also, it is currently embedded within the open source PARSIR (PARallel SImulation Runner) package [40], but it could be encapsulated in other PDES platforms.

Beyond presenting our proposal, in this article we also report experimental data for assessing it, which have been collected running different real-world discrete event simulation models on top of a shared-memory machine equipped with 40 CPU-cores and 64GB of RAM organized in 4 NUMA-nodes.

The remainder of this article is structured as follows. In Section 2 we discuss related work. Section 3 presents our NUMA-ubiquity architecture. Its integration in PARSIR is discussed in Section 4. Section 5 provides the outcome of our experimentation. The conclusions are discussed in Section 6.

# 2 Related Work

The optimization of locality of memory accesses for parallel applications running on top of NUMA platforms is a topic deeply studied in the literature. Various solutions have focused on specific allocation mechanisms in order to improve the actual locality of memory accesses by threads [14, 42]. At the same time, other proposals have introduced algorithms aware of NUMA asymmetry, for example for handling specific data structures like priority queues [53], or for supporting the access to application data on the basis of Fast Fly-Weight Delegation (FFWD), where threads are asymmetric and the access to data passes through requests to threads pinned to specific NUMA-nodes [44]. Other additional proposals try to capture data affinity towards threads running on specific CPUs by using hardware-level facilities. These include statistics exposed by memory controllers [3, 9], software-managed TLBs [25] (programmed ad hoc to gain information on the memory access pattern), or instruction-based sampling [12]. In all these works, a buffer (e.g., a page) used by the application is always placed on a single NUMA-node of the architecture, and in some cases needs to be explicitly migrated across NUMA-nodes. Our NUMA-ubiquity solution is fully orthogonal, since we guarantee the presence of data—the simulation object state—on multiple NUMA-nodes at all times during the execution.

Some solutions rely on discerning the data-sharing (or data-flow) pattern among various threads and/or processes through runtime profiling of real memory operations within the utilized data-exchange libraries. This category includes methods tailored for parallel applications leveraging MPI/OpenMP libraries (see, e.g., [23, 56]). Contrarily, in our solution, data (simulation object states) can be exchanged across threads with no prior-knowledge on the structure of the exchange pattern—hence with no knowledge on the rebalance policy used at the level of the PDES engine—while still supporting NUMA locality after any object-to-thread reassignment operation.

Other works have targeted the improvement of NUMA locality when considering data sharing among multiple processes (see, e.g., [13]) or among threads of a same process [18]. However, these techniques still require explicit migration of data (virtual pages) across NUMA-nodes, while we fully avoid any migration in our NUMA-ubiquity proposal. Rather, we use solutions for enabling the actual replication of the memory contents related to the state of a simulation object on the different NUMA-nodes, while still guaranteeing no need for instrumentation of memory-read instructions in order to transparently support the access to the correct NUMA-node—the local one.

In the area of PDES, the work in [58] addresses the latency asymmetries that appear in NUMA systems for optimizing the management of event buffers—by default accessible by multiple threads—at the PDES engine level, while assuming data partitioning in terms of accesses by threads to the simulation objects. This work is fully orthogonal to our proposal, since we focus on the NUMA access optimization when targeting the actual states of the simulation objects, under the scenario of dynamic reassignment of objects to threads (no data partitioning) which is the core building block for load balancing. Consequently, our proposal is much more tailored for scenarios where the volume of memory accesses carried out by the logic embedded in the event handler results non-negligible—and has the potential for causing non-minimal numbers of additional clock cycles if NUMA locality tends to disappear when simulation objects to threads reassignment takes place for load balancing. As for this aspect, we also note that event-queue management cost is commonly workload-independent (essentially constant-time for many optimized event-queue implementations), whereas user-level state-access cost is workload-dependent and can involve arbitrary data structures.

The work in [32] presents an architecture where the state of any simulation object is at any time located on a unique NUMA-node, which is selected dynamically upon an object-to-thread rebalance. This solution is still different from our proposal, since it requires the explicit employment of operating system services for migrating pages across the different NUMA-nodes. The corresponding cost can become relevant when frequent rebalance needs to be carried out because of changes of the simulation workload along time. Instead, our solution has the fully new feature of avoiding migrations, while still enabling accesses to the object state in the local NUMA-node of any CPU where the thread in charge of the object is running.

Tradeoffs in terms of optimizations in the memory access locality vs the reductions of the costs for migrating simulation objects across the NUMA-nodes have been presented in [30]. This solution also exploits the cache level of the hardware platform to tackle the costs of RAM accesses, particularly in NUMA platforms. In more detail, the fraction of simulation objects that is guaranteed to be accessed on the local NUMA-node where the thread is running is less than one hundred percent since migration involves a reduced number of objects when a rebalance operation is carried out. Hence, the actual optimization of the NUMA part of the accesses, is guaranteed to be reached only on the long term, and under stable workload conditions. Contrarily, with our NUMA ubiquity proposal we guarantee that memory accesses are fully supported to take place on the local NUMA-node while at the same time avoiding all costs related to the migration of virtual pages.

The work in [7] presents a study on the impact of state saving in speculative (optimistic) PDES in NUMA platforms. In fact, the state saving operation is memory-intensive, and the work examines what components of the memory management architecture are more impacted when using state saving. This work is essentially oriented to investigating the impact of specific protocols used for speculative PDES, rather than to presenting solutions for optimizing NUMA accesses related to the simulation object states, as instead we do with our NUMA-ubiquity proposal.

# 3 NUMA Ubiquity

## 3.1 Reference Framework and Target Application Features

Our ubiquity solution for PDES on NUMA systems is tailored for common PDES platforms where each thread involved in the simulation execution runs, at anytime, either engine level tasks (such as event-queue management tasks) or application level tasks (the actual processing of simulation events). In our reference PDES platform, which as mentioned relies on the C programming language, the latter tasks are triggered through a classical `ProcessEvent(...)` callback function offered by the application level code. This callback implements the event-handling procedure, and receives as parameters the identifier (numerical code) of the simulation object that is taking control via the callback, the payload of the event to be processed, as well as the memory address (the logical address) of the data structure starting from which the state of the simulation object is represented in memory.

Through the usage of pointer-based linkage, the actual state of the simulation object can be structured in arbitrary ways, just depending on the choices of the simulation model developer. In general, the usage of the API offered by the MALLOC library allows each simulation object to acquire new chunks of memory for recording its state information (e.g., in a list of records) or to release these chunks to the memory allocation system when they are no longer needed. Both allocation and de-allocation operations of memory chunks related to the state layout of the simulation object take place when the object has taken control via the `ProcessEvent(...)` callback function.

Each simulation object is a sequential entity that is managed at any wall-clock-time instant by one of the threads running the simulation engine. In particular, we say that the simulation object is assigned to that thread. Such an assignment can change over time, enabling the simulation objects to be redistributed among the threads, according to load-balancing policies that are proper of the specific PDES platform, and are essentially orthogonal to the NUMA-ubiquity solution we present in this article. In relation to this aspect, the threads across which the workload of simulation objects is redistributed can belong to either the same process or to different processes depending on the specific architecture of the underlying PDES platforms.

Our target is the one of enabling effective memory access of threads to the simulation object states when running on (large-scale) NUMA platforms. We pursue this target independently of the assignment of simulation objects to threads, as determined by load balancing. To this end, with no loss of generality we assume that each thread is pinned to a specific CPU—this is a common solution from the literature on parallel applications [30, 37]—which is in its turn mapped to a specific NUMA-node of the platform. In this scenario, the objectives of our NUMA-ubiquity proposal are the following ones:

- upon load-balancing, once a simulation object is reassigned to whatever thread—which is pinned to a CPU mapped on whichever NUMA-node $X$—we guarantee that each read access to the state of the simulation object will occur accessing memory on the local NUMA-node $X$;

- the guarantee of local NUMA accesses from node $X$ is offered without any kind of virtual page migration (in physical memory) across the NUMA-nodes; hence we do not require any migration of the object state to NUMA-node $X$ upon its reassignment to the thread;

- a read access to the state of the simulation object does not require any code instrumentation for discriminating to what NUMA-node it needs to be routed.

Overall, our objectives are the ones of enabling threads pinned to CPUs mapped to different NUMA-nodes to always read from the simulation-object state as if it was *naturally placed* on the local NUMA-node. At the same time, such locality is guaranteed without the need for moving the state of the simulation object across the NUMA-nodes for creating CPU vs data affinity—hence avoiding data migration costs at all—and with no additional instruction inserted in the event-handler code in order to determine to what physical page the read access needs to be routed—this fully avoids any software-level cost for achieving the advantages provided by NUMA locality when executing read operations.

The above guarantees play a relevant role in scenarios where simulation applications have non-negligible event processing weight for which, reducing the CPU-cycles for performing memory accesses according to our NUMA-oriented solution, can lead to a significant reduction of the execution time of the simulation. At the same time we note that, if event processing has a negligible relative weight compared to other tasks to be carried out by the worker threads of the PDES platform, then already existing optimizations of simulation engines can be exploited for performance/scalability improvement (see, e.g., [4, 47, 41]). In any case, as we discussed in Section 2, the literature results do not cover the optimization of locality on NUMA platforms thanks to ubiquity and the avoidance of migration of the simulation object state across the NUMA-nodes, which are instead the core objectives of our work

Contextually, our optimization of read accesses in NUMA platforms is expected to provide benefits for workloads where the execution profile of the events is read-intensive—hence NUMA-local reads can definitely help. This comes from the fact that our NUMA ubiquity solution requires handling memory writes with particular mechanisms that can lead to a cost. A reduction of this cost—thanks to a reduced volume of memory writes per event—leads therefore to effective exploitation of our solution. Anyway, in real-world complex simulation applications we can expect that simulation object states are organized as generic scattered data structures (e.g., lists and/or hash tables), whose traversal intrinsically leads to the incidence of reads from memory.

Finally, we note that nothing prevents the usage of our proposals supporting NUMA ubiquity on each single NUMA machine when the overall computing platform running the simulation is a cluster of this type of machines.

## 3.2 Memory Segments Hosting the Simulation Object State

Our NUMA-ubiquity solution is based on a mechanism that assigns to a simulation object segments of memory for serving its memory allocation requests—namely, its calls to the API functions of the MALLOC library. Hence, the memory chunks that will form the state of the simulation object will be located inside these segments, which are managed according to our NUMA ubiquity scheme.

Each segment of memory is requested to the operating system via common memory mapping system calls. In particular, for our Linux implementation we relied on the `mmap(...)` system call. However, with our solution, *multiple memory areas* are actually mapped when the segment's memory is requested from the operating system, each one made of contiguous virtual pages. The characteristics of these memory areas are:

a) They are all of the same size—hence being formed by the same number of virtual pages;

b) They are all contiguous to each other—hence the start address of one of the areas corresponds to the end address of the preceding area;

c) Each of them is bound to a different NUMA-node of the architecture—hence the memory pages of one area will be materialized by the operating system in a different NUMA-node of the underlying hardware architecture.

As for point c), its feasibility is immediate since Posix operating systems (e.g., Linux) offer system calls for indicating to the operating-system kernel that sets of contiguous logical pages need to be materialized on RAM frames belonging to a specific NUMA-node. The classical example is the `mbind(...)` system call. Overall, each memory area belonging to the segment can be mapped and requested to be put on a specific NUMA-node of the architecture just exploiting the couple of `mmap(...)` and `mbind(...)` operating system services. We also note that the `mmap(...)` call can be executed with the `MAP_SHARED` flag indicating that the actual memory area can be accessible by threads that can belong to different processes.

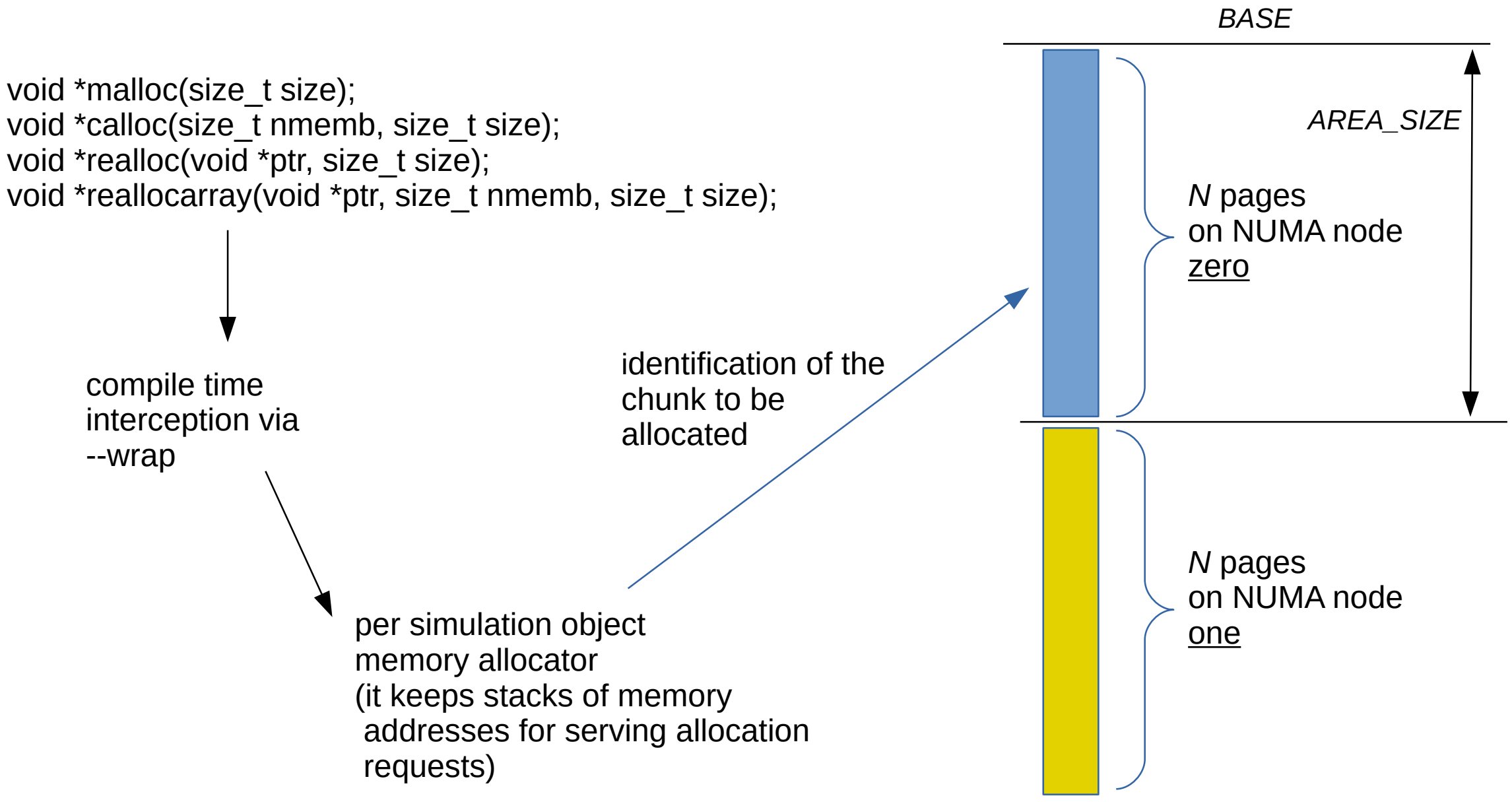

Figure 1: Memory segment reserved for a simulation object.

An example scheme of this type of memory setup of an individual segment is shown in Figure 1, where we consider the simple case of two different NUMA-nodes (node zero and node one) in the underlying hardware architecture. In this figure, we represent the memory areas of the segment, related to the two different NUMA-nodes—each made of $N$ pages—with a different color, just to make the representation more easily interpreted. The figure also shows how we support serving memory allocation requests coming through the MALLOC API in our architecture. In particular, we intercept these calls via the `--wrap` flag offered by the `gcc/ld` compilation toolchain on Linux, and we pass control via the interception to our own memory allocation system for serving the requests of chunks coming from the simulation object that is currently processing an event. In our implementation we relied on a stack allocation mechanism for serving memory requests of a given size, and we aligned the implementation to the actual MALLOC library, hence delivering chunks that are of size (number of bytes) set to a power of 2—with 32 bytes representing the minimal size of managed chunks.

The stack of memory addresses that allow the identification of the position in memory of the different chunks are not kept into the segment destined to the simulation object. Rather, they are kept into an aside area used to implement the memory allocation system for the simulation object. We recall again that an individual segment (like the one depicted in Figure 1) is used for serving the memory allocation requests coming from a specific simulation object. Hence, the aside area where the addresses of free chunks are kept by the memory allocation system is indexed on the basis of the identifier of the simulation object that is being executed by the thread on CPU. We also note that such aside area can be mapped to shared memory—still via the aforementioned `MAP_SHARED` flag—hence being accessible either by threads in a same process or by threads in different processes.

Each time a memory allocation request is issued while processing an event at the simulation object, the per-object memory allocator returns a chunk-address $ADDR$ falling in a segment, which satisfies the following constraint

$$BASE \leq ADDR < BASE + AREA_SIZE \tag{1}$$

where $AREA_SIZE$ is the size—expressed in number of bytes—of each individual memory area standing into the segment of memory, and $BASE$ is the starting address of the zone of memory that has been mapped for the segment. Hence, the chunks to be used in the simulation object state always stand at virtual addresses falling inside the first area of the segment of memory. For the specific case depicted in Figure 1, this would mean that these chunks will be hosted on NUMA-node zero. However, the memory positioning of the areas belonging to the memory segment destined to the simulation object might with no problem be bound to the NUMA-nodes following a different (e.g., reverse) order. In fact, still considering Figure 1, the first of the areas—the blue area—might have been bound to NUMA-node one, while the other area—the yellow area—might have been bound to NUMA-node zero.

We say that the NUMA-node where, at segment setup, the first area of the memory segment will reside corresponds to the primary location of the chunks belonging to the simulation object state, while all the other NUMA-nodes hosting the memory areas that do not correspond to the first one represent a kind of secondary locations for the simulation object state—in particular for the chunks of its state layout. On their turn, the memory areas will be referred to as primary or secondary, and their synergetic exploitation in our NUMA ubiquity solution will be explained in Section 3.3 and Section 3.4.

Clearly, the approach based on mapping logical pages for enabling the allocation of memory for the simulation object is a classical pre-allocation scheme. Anyhow, we note that pre-allocation from the operating system is the de facto standard approach used in common memory allocation libraries, like the standard implementation of the MALLOC library offered by GNU [15]. Hence, the solution we exploit does not contrast any best practice for memory allocation services.

Furthermore, pre-allocation according to the aforementioned scheme can take place multiple times along the simulation execution, just depending on the real memory demand of the simulation object for its state. Hence, at the startup we can simply pre-allocate one (or a few) segment(s). Additional segments, with structure similar to the one depicted in Figure 1 for the case of architectures with two NUMA-nodes, can be therefore preallocated at runtime only if requested depending on the simulation object memory demand.

## 3.3 Replicating Memory Updates into Secondary Memory Areas

Our solution for ubiquity of the positioning of a simulation object on the different NUMA-nodes is based on keeping the information placed in each area of a memory segment destined to the simulation object aligned to the information kept by any other area of the same segment. Hence, even though a memory chunk, provided upon a memory allocation request by the simulation object, will always stand into the first memory area of the segment—which is linked to a specific NUMA-node—with our solution we implicitly consider the chunk content as replicated on the other memory areas of the same segment—each one linked to a different NUMA-node. This is a baseline feature for enabling whatever thread, pinned on a CPU mapped to whichever NUMA-node, to access the simulation object state in read mode by just relying on NUMA-local memory accesses.

Also, our chunk-replication mechanism is based on having the chunk replicas positioned exactly at the same offset inside the different memory areas as the offset of the chunk that stands in the first memory area. This directly comes from the alignment of the content of all the different memory areas of the segment. In particular, as depicted in Figure 2, considering a chunk that has been provided to the simulation object for usage, which has the logical address $ADDR$ satisfying Equation (1), we consider its content as replicated, with the replicas positioned at the addresses

$$ADDR + i \times AREA_SIZE \tag{2}$$

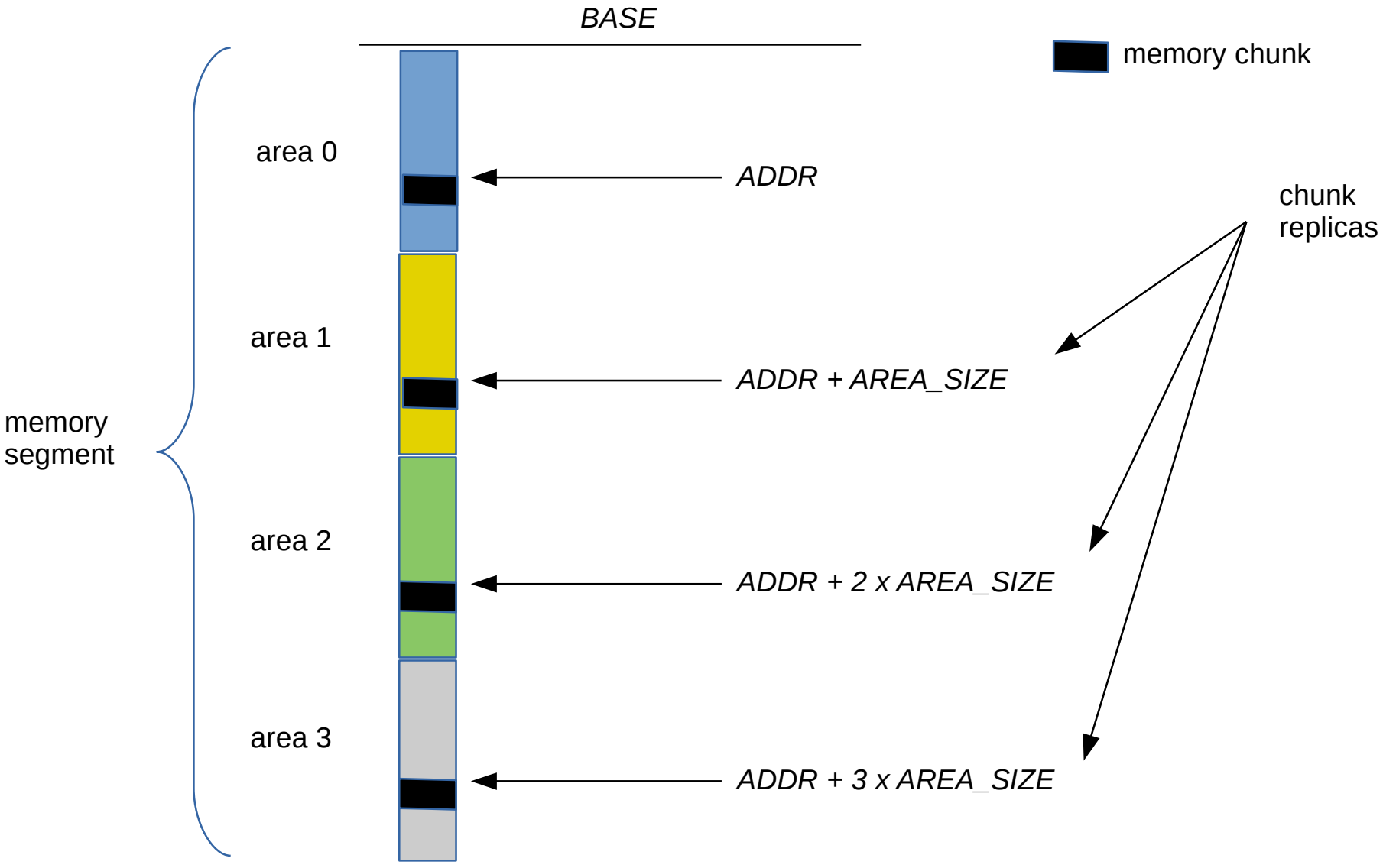

Figure 2: Replication of the chunk content on the different memory areas of a segment - $NUMA_NODES = 4$.

with $1 \leq i < NUMA_NODES$, where $NUMA_NODES$ represents the total number of NUMA-nodes of the underlying hardware platform. Clearly, if $NUMA_NODES$ is set to the value 1, meaning that the platform is UMA (Uniform Memory Access), no replicas of the chunk are placed in any point of memory, just because each memory segment is made by a unique area bound to the single memory node of the hardware platform. In this scenario, no actual need for replicating the content of the simulation object state—namely, the chunks currently used for keeping the state information—is required for speeding up the memory access by the different CPUs.

In our solution, the replication mechanism is fully transparent to the simulation application code—hence it is fully transparent to the simulation application designer/developer. In particular, this is achieved via the following two orthogonal solutions, which are used in combination:

1) Each instruction included in the executable code of the event-handler procedures of the simulation program, which updates a memory location that is kept in a chunk belonging to the simulation object state, is replaced via instrumentation of the binary code by a set of instructions that lead to report the same memory update in all the different memory areas of the segment. In particular, the memory update is reported at the same area-offset as the offset used by software in the first memory area of the segment. As an example, if the original code of an event-handler procedure has a memory writing instruction like “`mov %rcx,(%rdx,%rax,1)`”, on a two NUMA-node platform this instruction is instrumented according to the following solution “`mov %rcx,(%rdx,%rax,1); mov %rcx,AREA_SIZE(%rdx,%rax,1)`” in order to enable the memory update to be executed in a replicated manner on both the first memory area—for which the write-destination address is `(%rdx,%rax,1)`—and the successive memory area—for which the write-destination address is `AREA_SIZE(%rdx,%rax,1)`.

   For such instrumentation of the binary code, we exploited MVM (Memory Virtual Machine) [38], a lightweight instrumentation package we developed, which enables the identification of whatever memory-writing instruction and enables executing whatever set of instrumentation instructions when the program flow passes through the memory writing-instruction. At the same time, MVM allows bypassing instrumentation of memory-writing instructions that have a stack location as a target. This matches with our objectives, since replication of the chunk content across NUMA-nodes (and memory areas) in our solution implies replication of heap-located memory that belongs to the current state of a simulation object. Stack locations are fully excluded from replication since they just support the correct execution flow of the thread that currently handles the simulation object.

In any case, the final user of our NUMA ubiquity architecture might exploit other approaches to instrument the simulation model code—for example a compile-time macro-based approach where a macro for updating the state simply reports the update on the different areas where state replicas reside.

2) Each library function invoked by the event-handler procedures, which receives as input a memory area—a pointer `ptr`—for executing a memory update, is run through a wrapper. This wrapper is setup by relying on the `--wrap` flag offered by the `ld` compiler. Before returning control to the code of the event-handler procedures, the wrapper of the library function reports the memory update really performed by the invoked function to all the areas forming the segment where the simulation object state is hosted. Also in this case the area-offset used for the identification of the memory locations to be updated in the different zones corresponds to the offset associated to the first memory area. Hence, according to Equation (2), the actual address of the $i$-th memory area where the replica stands and we need to report the memory update is simply computed as $(\texttt{char}*)\texttt{ptr} + \texttt{i} \times \texttt{AREA_SIZE}$. At the same time, the number of bytes that are reported (copied) in the $i$-th memory area where the replica stands is either determined on the basis of the type of the `ptr` pointer or is determined on the basis of the outcome of the library function execution (e.g., using its return value). Also, as for the aforementioned case 1) related to native code blocks of the event handlers, our wrappers of standard library functions exclude the execution of memory update replication tasks if the target memory area touched by the library function is in the thread stack.

Considering the above solutions for managing the replicas of a chunk belonging to the simulation object state, our general expectation for the target applications we mentioned in Section 3.1—which are likely more read-intensive than write-intensive—is a very limited overhead compared to the scenario where the update is carried out on a single copy of the chunk—as it occurs in common setups of PDES software where ubiquity of the object state across the different NUMA-nodes is not exploited.

Last but not least, when replicating the memory writes according to the aforementioned mechanisms, any chunk replica that is kept in a memory area different from the first one of the segment always inherits correct pointer-based references to chunks that stand on the first memory area. In fact, the references correspond to the ones that have been written—and are kept—by the corresponding chunk standing in the first memory area.

## 3.4 Dynamic Switch Between Primary and Secondary Memory Areas

As hinted, our ubiquity solution for NUMA platforms has the objective of making any thread that starts taking care of whatever simulation object to access the object state via memory read operations just occurring on the local NUMA-node where the thread is running. This is expected to reduce both memory-access latency and traffic on the interconnection across the NUMA-nodes. At the same time, our solution fully avoids any runtime migration of the object state across the different NUMA-nodes when a switch in the workload assignment occurs across different threads. In fact, the object state (its chunks and their content) is already replicated on all the NUMA-nodes, as explained in Section 3.3.

To reach this objective, we also want to manage local NUMA accesses while paying no cost related to software instrumentation of memory read operations for discriminating on what NUMA-node the access needs to fall. In fact, as pointed out in Section 3.1 when discussing our target PDES applications, read operations can constitute the significant part of the memory accesses in simulation models with complex object states, e.g., based on pointer-linked dynamic data structures that need to be traversed when an event is processed. Hence, the avoidance of their instrumentation can actually lead to avoiding non-negligible overhead in our NUMA ubiquity architecture.

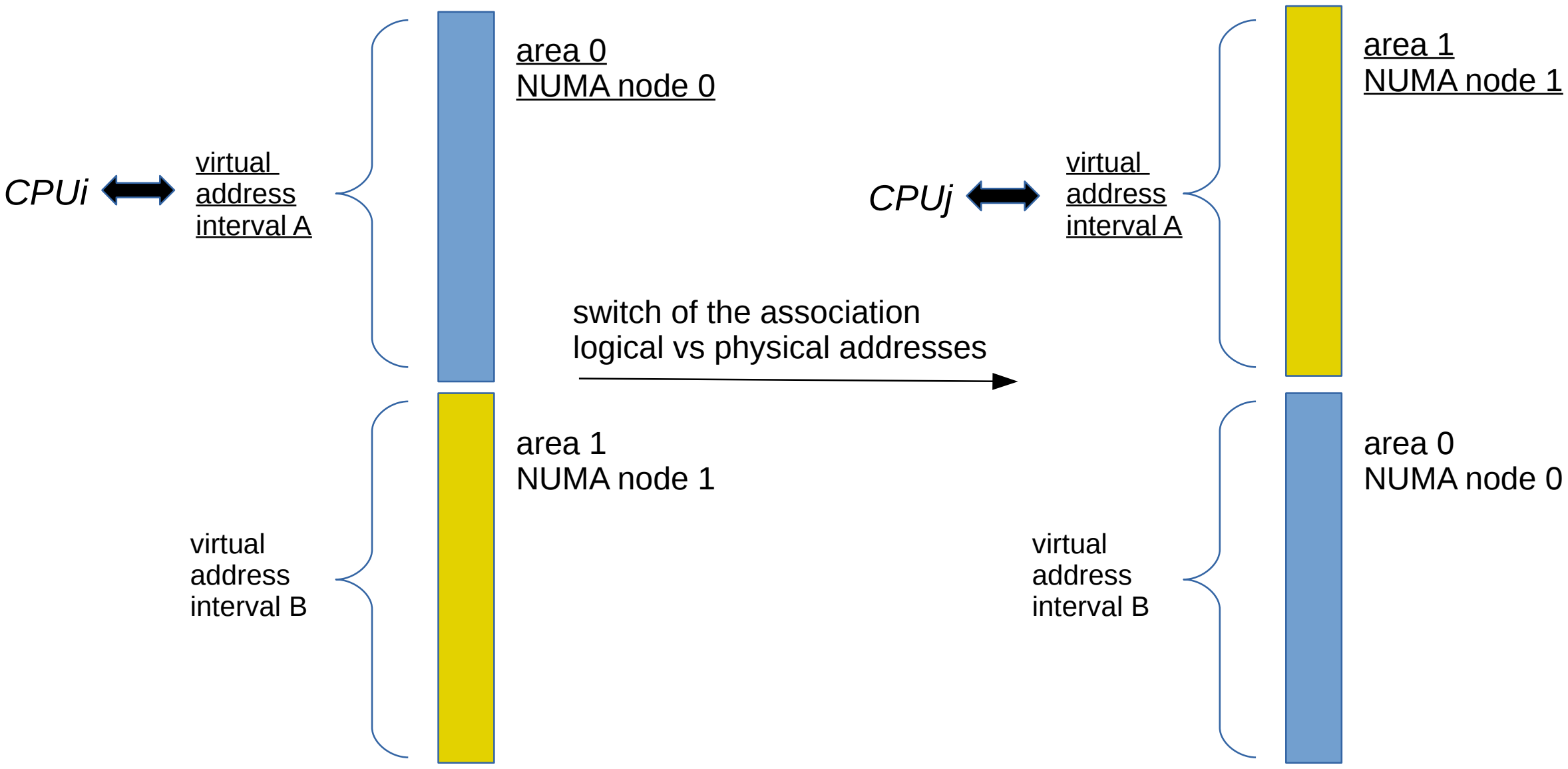

Figure 3: Switch of the association between logical and physical addresses upon simulation object reassignment from a thread running on $CPU_i$ (NUMA-node 0) to the thread running on $CPU_j$ (NUMA-node 1).

The core point to address the matter does not deal with the actual RAM positioning of the object state—hence it does not deal with the physical addresses of the pages that host the chunks of the object state. Rather, it deals with the management of logical addresses that are used by the event-handler software for accessing the chunks belonging to the simulation object state.

For enabling whatever thread to run the same identical event-handler code for accessing the object state—with no distinction on whether we need to access the chunks’ replicas hosted on a specific NUMA-node for reading state information—any memory read occurring in the state of a simulation object needs to always refer chunk contents at the same identical logical addresses. Contextually, these addresses need to correspond to the ones that are returned to software by the memory allocator serving the simulation object requests.

As we hinted in Section 3.2, the granting of chunks for their usage upon memory allocation requests only occurs selecting the chunk addresses from the first memory area of whatever segment—even though each chunk is then replicated by posting its updates on the other memory areas. Hence, for using the chunk replicas that are hosted in a different area—in particular in a different NUMA-node—we need to dynamically switch the association of logical to physical addresses. In particular, we need to remap the interval of logical addresses associated to the first memory area of the segment to the physical addresses of the memory area hosted on the local NUMA-node where the thread that starts managing the simulation object resides.

In Figure 3, we show an example where the simulation object that was initially processed by a thread pinned to $CPU_i$ on NUMA-node 0 is then reassigned to a thread that is pinned to $CPU_j$ on NUMA-node 1. In this scenario the two memory areas forming the segment used to serve memory requests by the simulation object need to be inverted in terms of mapping of logical to physical addresses. This leads to reach NUMA-node 1 when accessing the logical address of whatever chunk of the object state. At the same time, we start reaching NUMA-node 0 when using the addresses related to the second memory area of the segment. These addresses are fully adequate for supporting the replication of the updates of the content of a chunk, as described in Section 3.3. Overall, after the remap of logical to physical addresses, the chunk replicas that were originally placed on the secondary memory area become the primary ones, while the chunk replicas that were originally placed on the primary memory area of the segment become the secondary ones.

Clearly, this solution correctly works independently of the number of NUMA-nodes (and chunk replicas) and independently of what is the NUMA-node where the primary hosting of the simulation object chunks is initially setup. In particular, we may have the segment destined to the simulation object organized in such a way that its first memory area—originally hosted on NUMA-node $X$ is switched with, e.g., the third memory area originally hosted on NUMA-node $(X+2)\%NUMA_NODES$. In this scenario, we just need to switch the two areas, in terms of their reachability via logical addresses, while leaving all the other areas reachable using the already setup logical addresses.

To support the remapping of logical to physical addresses in an effective manner, we made choices in terms of size and alignment of the memory segment, as well as of its internal memory areas. In particular, the parameters that determine the size of the segment that is pre-allocated for a simulation object depend on the memory management behavior of our target processor, which is an x86-64 one. This processor specification leads to managing logical addresses via a 4-level page table, where the lowest level one—called the PTE table (PTE-T)—has 512 entries. These are used to manage 512 pages, each of 4KB size. Also, the page table standing one level up to PTE-T is referred to as PDE table (PDE-T). It also has 512 entries, each one used to find the corresponding PTE-T in memory. Hence, one entry in PDE-T allows managing 512 pages of the address space. This represents our memory area size when pre-allocating memory zones in the segment destined to a simulation object. Therefore, coming back to Figure 1, $N$ would be set to 512.

According to this setup, we have that a single entry of PDE-T allows mapping to physical memory 512 pages, and their logical addresses. Hence, to remap these logical addresses to a different physical memory region—namely, a different NUMA-node—we can just switch two entries in PDE-T.

To support this task, our Linux Kernel Module (LKM) that is included in the NUMA-ubiquity architecture offers a new system call, which is just used to access the page table and to perform the swap of two entries of PDE-T, also invalidating the TLB of the CPU where it runs. Actually, the system call can switch more than a single couple of PDE-T entries, since we may have more memory segments reserved for a simulation object. Hence, each segment needs to be managed in order to enable the switch of a couple of its memory areas. The signature of the system call we added is the following one:

```
int memory_switch(int num_couples, char * base[], int first_area[], int second_area[])
```

where

- `num_couples` indicates the number of couples of areas to be switched;

- `base[]` is the array (of `num_couples` elements) that allows the identification of all the base addresses of the segments for which the switch needs to be carried out. It enables the identification of the PDE-T zones used for managing the memory areas of each segment;

- `first_area[]` is the array (of `num_couples` elements) that allows the identification of the index of the first area (one per segment) to be switched;

- `second_area[]` is the array (of `num_couples` elements) that allows the identification of the index of the second area (one per segment) to be switched.

Overall, once identified the zone of PDE-T—its entries—where a given segment with `base[x]` base address is managed, the system call simply switches the `first_area[x]` entry of that PDE-T zone with the `second_area[x]` entry of that same zone. Additionally, when calling the `memory_switch(...)` service the effect is the one of modifying the content of the page table associated with the calling thread—the one that starts taking care of the simulation object because of a load balancing decision—which can run in whichever process at the level of the PDES platform. Hence, our approach can be exploited either in PDES systems fully relying on threads of a single process, or in PDES systems where multiple processes are executed on top of the NUMA machine, and a simulation object starts to be managed by whichever thread of a specific process—which runs on whichever NUMA-node—after a dynamic workload migration.

An additional explanation needs to be provided in order to fully depict the core activities of this system call. In particular, in all modern operating systems, like Linux, when a memory area is mapped for future usage, its pages are not really materialized in RAM until they are really accessed. This takes place through a page-fault that passes control to the operating system kernel when the access to one of these non-materialized logical pages occur. In this case, the page-fault handler will use the address specified by the machine instruction that is accessing the page in order to select the corresponding mapped virtual memory for the materialization of the logical page into a frame, and for identifying the affinity of the page to NUMA-nodes—in our case as specified via the `mbind(...)` system call after the memory area is mapped.

If the faults occur after a switch of the association between logical and physical addresses, this will lead the operating system kernel to materialize the page on the NUMA-node associated with the original area reachable via that memory address. As an example, considering Figure 3, a page-fault for page materialization after the switch of the virtual address interval $A$ to the memory area hosted on NUMA-node 1 will lead a page of this area to be materialized on NUMA-node 0. This occurrence will misalign the correct location of pages into NUMA-nodes, depending on the actual area they belong to. In order to resolve this problem, the system call we introduced, beyond switching logical to physical memory mapping—via the update of the page table—also switches the NUMA-node affinity mask—which was originally set via the `mbind(...)` system call—of the two switched zones, thus preventing the above problem at all. In more detail, the switch of the affinity masks takes place by swapping the pointers to the `struct mempolicy` which are found in the two `struct vm_area_struct` instances that are at kernel level associated with the two virtual address intervals $A$ and $B$.

Still in relation to the kernel level behavior of the system call we designed, as mentioned its work consists in switching couple of entries in PDE-T in order to make them point to different PTE-T tables (each managing 512 pages). For correctness, these PTE-T tables need to already exist when the switch takes place, hence to resolve this problem, we force the materialization in memory—and hence the setup of the corresponding PTE-T—of a single page of the memory area, by simply writing on it a null initial byte when the memory segment is reserved for the simulation object[1].

Finally, we note that the only cost we incur for supporting local NUMA accesses in read mode when passing a simulation object to a thread that is pinned to a CPU on a different NUMA-node is exactly the cost for executing the `memory_switch(...)` system call. Considering the latest developments at the hardware level, and the support of the fast system call path on modern processors, this cost is expected to be minimal. Also, we recall that a single switch of just two entries of PDE-T enables re-associating virtual to physical mapping of up to 2MB of memory (512 pages of 4KB each). The cost of this operation is absolutely negligible compared to the cost that would be paid for the real NUMA migration of such an amount of memory (e.g., via the `move_pages(...)` system call) in order to enable locality of NUMA accesses by the thread that is at runtime charged of the simulation object.

[1] The same reasoning applies to PDES engines that use huge pages. In this case, the engine would simply pre-reserve a larger amount of physical memory for materializing the page. However, this choice is orthogonal to the system architecture we present and depends solely on the design choices of the PDES engine.

## 3.5 Ubiquity on a Subset of NUMA-nodes

By the previous descriptions, our NUMA ubiquity solution requires that the update of a memory location in a chunk is replicated on all the different memory areas of the segment where the chunk replicas are placed. This is essentially the unique source of overhead we pay along the critical path of the execution of the thread once it has been charged with a specific simulation object in an object-to-thread rebalance operation at the level of the simulation engine.

In this section we discuss an approach that can be exploited at the level of the simulation engine in order to further reduce such an overhead. In particular, the reduction can be achieved by having a small number of replicas of the content of a chunk even though we execute the simulation on a shared-memory machine equipped with a larger number of NUMA-nodes. Overall, a chunk could be replicated not across all the NUMA-nodes but only over a subset of them, leading to a reduction of the number of memory updates (for updating the replicas) required when a write operation to memory is carried out by the application level simulation software on the primary copy of the chunk—the one that stands in the virtual address interval associated to the first area of the segment.

All the solutions we described for managing a number of replicas equal to the number of NUMA-nodes still work correctly in the scenario with a lower number of replicas compared to the number of NUMA-nodes. Also, the `memory_switch(...)` system call we designed still enables replacing the logical address interval associated with a given area of a segment (e.g., the first one) to a different NUMA-node, among those where the memory areas of the segment are really replicated.

Therefore, the only limitation we may have when replicating the chunks belonging to the object state across a subset of NUMA-nodes is that we could reassign a simulation object to a thread pinned to a CPU mapped on NUMA-node $X$ while not having the replica of the simulation object chunks on that same NUMA-node. Anyway, this scenario does not introduce problems in terms of the possibility to run the simulation correctly, since in this case no reassignment of the logical to physical addresses will occur for this simulation object, and the thread in charge of the object will simply process its events while accessing the object state on the original NUMA-node where its primary copy resides.

Anyway, it is possible that replicating the simulation object state on a subset of the NUMA-nodes of the hardware platform can provide sufficient flexibility for enabling local NUMA accesses after a rebalance operation of simulation objects to threads. In particular, the simulation engine can organize the simulation objects into groups, where a group represents the set of objects that have their state replicas placed on a specific NUMA-node. We indicate with $G_i$ the set of simulation object identifiers (IDs) that have a replica of their state placed on the $i$-th NUMA-node of the hardware platform. Then, when an object-to-thread rebalance operation needs to be executed at the level of the simulation engine, this rebalance can be carried out by re-partitioning the simulation objects across the threads on the basis of their belonging groups. This would require including at the simulation engine level the organization in groups, in order to apply adequate policies for the rebalance while still exploiting partial replication.

Starting from $G_i$ we can build a set $\phi_i$ which contains the IDs of the objects in $G_i$, counting them exactly the number of times these objects are replicated in the NUMA architecture. Each set $\phi_i$ has a maximal cardinality equal to $NUMA_NODES \times NUM_OBJECTS$, where $NUM_OBJECTS$ denotes the total number of simulation objects of the simulation model—in such a case, each object is replicated on the $i$-th NUMA-node, and the number of replicas of the object is equal to the number of NUMA-nodes in the machine. Considering the actual granularity $|\phi_i|$ of $\phi_i$ sets—which depends on the real number of replicas of the objects—we can express with the following formula the minimal fraction $\rho$ of the overall set of simulation objects that can be run by a specific CPU—namely, by the thread pinned to that CPU—after a rebalance operation while still enabling local NUMA accesses thanks to replication:

$$\rho = \frac{\overset{min}{\scriptstyle 0 \leq i < NUMA_NODES} \; |\phi_i|}{NUMA_NODES} \times \frac{1}{NUM_OBJECTS} \tag{3}$$

By Equation (3), we see how for low values of $NUMA_NODES$, say when it is set to the value 2, $\rho$ reaches the value 1 as soon as the group $\phi_i$ with the minimal cardinality has $2 \times NUM_OBJECTS$ elements. Hence, we have maximal flexibility of reassigning the whole set of simulation objects to the CPUs on a specific NUMA-node, while still ensuring local NUMA accesses, by having two copies of the object memory chunks (the original one and a replica). At the same time, for large values of $NUMA_NODES$, say when it is set to 8 (we recall that the value 8 is commonly considered large for typical off-the-shelf high-end platforms, in fact it is, in some cases, only reached if the machine offers the Sub NUMA Clustering support [55]) and identical replication of the objects—giving rise to minimal cardinality $|\phi_i| = 2 \times NUM_OBJECTS$—we still guarantee that at least 1/4 of the overall set of the simulation objects can be assigned to the threads running on whatever NUMA-node in a rebalance operation—hence being manageable by a given CPU mapped to that node—while still ensuring local NUMA accesses through our solution.

Overall, for larger values of $NUMA_NODES$ we still have the possibility to be flexible while reassigning the simulation objects to the different threads of the simulation engine with limited numbers of replicas of the object state.

Also, we note that partial replication over a subset of NUMA-nodes of the platform, beyond being a means for reducing the overhead associated with the updates of the replicas of chunks belonging to the state of the simulation objects, can also represent a means for reducing the memory usage by our solution, both at logical and physical levels—thanks to the reduction of the number of memory areas in each segment compared to the number of NUMA-nodes in the underlying computing platform.

As a last note, NUMA platforms can have asymmetric delays for the access to different NUMA-nodes [55]. Considering this characteristic in combination with non-full replication, replicas can be placed on the farthest NUMA-nodes. This still reduces read-access latency, since reads that would otherwise access remote memory can instead be served from a closer replica, while keeping the replica synchronization cost low.

# 4 Integration in PARSIR

We have integrated our NUMA-ubiquity proposal in the PARallel SImulation Runner (PARSIR) open source package [40]. It offers a synchronous PDES algorithm with constant global lookahead, where the execution of simulation events is supported via a set of optimizations. In particular, batch processing of the events is carried out for each individual simulation object, so as to reduce the incidence of cache misses involving the state of the object. Also, the data structures implementing the event queues are organized in order to highly increase the likelihood of disjoint access parallelism by the threads running the PARSIR engine. The work in [39] provides data for a comparison of PARSIR with other well known packages for PDES (i.e., [20, 31]), showing its superior performance/scalability for simulations of classical benchmarks run on top of a multiprocessor shared-memory machine. This makes it an ideal PDES platform for integrating and evaluating NUMA ubiquity. Even more important, PARSIR already offers an optimized management of NUMA platforms. Hence, even more so it represents a suitable environment for demonstrating the actual relevance of our NUMA ubiquity proposal, as an orthogonal optimization to exploit.

In particular, PARSIR already controls the placement of simulation objects on different NUMA-nodes, and offers prioritized access of threads to objects on local NUMA-nodes. More in detail, each time a load redistribution is carried out, any thread atomically acquires the ID of a simulation object, and starts processing its events in the current virtual time window before acquiring another object ID. This leads a thread to become responsible for processing an object that can be (or starts being) more or less loaded in terms of events—on the basis of the ones that already stand as scheduled for processing in the current window. In the scenario of a more loaded simulation object, the thread will necessarily delay its attempt to take other IDs. Hence, threads that took the IDs of less loaded objects, more promptly acquire additional object IDs for processing their events.

Table 1: Details of the used computing platform

| processor type | #processors | #cores per processor | #cores total | RAM total | #NUMA nodes | RAM per node |
| --- | --- | --- | --- | --- | --- | --- |
| Intel Xeon Silver 4210R | 4 | 10 | 40 | 64GB | 4 | 16GB |

The above acquisition of IDs is carried out by initially consuming the IDs of objects placed on the local NUMA-node where the thread is running. Hence, the thread steals an object that resides on a remote NUMA-node only in the scenario where the local objects have already been fully reassigned.

For workload-homogeneous models, this handling of NUMA asymmetry likely leads to very good locality of accesses to NUMA-nodes by threads. However, for models with non-homogeneous workload—like models where the actual load of the events changes in a diverse manner for the different simulation objects—the inclusion of our NUMA-ubiquity solution can provide a definitive advantage. In fact, NUMA ubiquity can definitely help when no prior-knowledge on the workload can be exploited for optimizing the placement of data (objects) on the different NUMA-nodes—this is the case of simulation models with complex non-symmetric and time-varying dynamics.

In any case, in our integration of NUMA ubiquity in PARSIR, we still decided to keep its baseline operating mode for reassigning simulation objects to threads via the acquisition of object IDs. However, for scenarios where objects are not replicated on all the NUMA-nodes of the machine, we still prioritized the acquisition of IDs of simulation objects that have at least one replica of their state on the local NUMA-node where the thread is running.

Finally, PARSIR has an execution profile based on simulation-time windows, whose length corresponds to the lookahead of the simulation model. While processing each window, the aforementioned policies for redistributing the objects (the load) across the worker threads—via the pick of the object IDs—are fully re-operated.

# 5 Experimental Data

## 5.1 Computing Platform

We carried out our experimental study on top of a shared-memory multiprocessor machine whose characteristics are shown in Table 1. The machine is equipped with 4 NUMA-nodes, with equal inter-node distances, allowing us to test our solution under different configurations for replicating the object state across NUMA-nodes. The total number of processors is 4, and each processor is connected to a socket close to an individual NUMA-node. At the same time, each processor offers 10 CPU-cores, hence a total number of 40 CPU-cores are available for running the worker threads of the PARSIR simulation engine[2]. The machine has been configured to run version 6.8 of the Linux kernel. Also, version 13.2 of the `gcc` compiler has been used to generate program binaries.

As an additional note, all the experiments have been executed by relying on 40 concurrent threads in the PARSIR engine, hence exploiting the overall computing power that is offered by the underlying hardware.

[2] Hyperthreading was disabled to avoid resource contention between hardware threads.

## 5.2 Benchmarks Applications

In this experimental study we used two real-world simulation models, targeting different scenarios. All the used configurations are described in this section. The source code of the models is available in the PARSIR repository [40].

### 5.2.1 Highway Model

One of the models we used has been developed in order to study mobility aspects on highways. It represents different zones of the highway—in particular each different Km of the highway—via a different simulation object. The object records the exact set of cars that are currently transiting in that zone of the highway. The cars are kept by the simulation object into a list of buffers linked via pointers, which rely on dynamic memory allocation/release—based on the API offered by the MALLOC library—each time a car enters/exits the highway zone modeled by the simulation object. These cars belong to different classes which in their turn express the different cruising speeds they would reach in the scenario of non-busy lanes in the highway. At the same time, the business of the lanes determines a decrease in the speed of the cars in order to enable keeping the correct safe distance. The highway can be configured in order to determine access and exit points where cars can enter/exit the highway. At the same time, the initial state of the highway can be configured to have different volumes of cars in the different zones.

Each time a car enters a highway zone, the set of cars that are hosted in that zone—in particular their list—is re-accessed in order to determine whether updates in the state of the zone need to be done. In particular, cars that move at different speeds can surpass each other, thus also determining the actual latency of traversal of the highway zone. The likelihood of occurrences of surpasses also depends on the density of cars in the zone.

In our setup of the Highway model, we simulated a highway of length 3000 Km—hence the model is made up by 3000 simulation objects, each one modeling an individual Km of the highway in both its directions—based on three lanes per direction. The speed limit has been set to 130 Km per hour, as it likely occurs for various highways (motorways) all over the world. Also, the initial volume of cars along the highway is distributed by having half of the highway busy with the number of cars matching the safe distance at the speed limit of 130 Km per hour, and the remaining half of the highway busy with about half of the cars residing in the other half. The higher density portion is associated with car entrance/exit points that allow modeling the access/exit to/from the highway for reaching destinations that can be likely considered as targets for vacations. Hence, the model has been set up in order to permit the study of the car flow in a medium/high traffic scenario, where cars accessing the highway in less busy parts move then towards the more busy parts related to the above cited vacation destination points.

In our usage of this model, the overall volume of cars that travel along the highway has been partitioned into three different car types, which tend to traverse the highway according to the speed limit—namely 130 Km per hour—or lower speeds—namely 120 and 110 Km per hour. In any case the actual speed the cars keep also depends on the density of cars in the specific zone they are currently traversing. More in detail, the speed of a car, beyond depending on the car type, depends on the ratio between the actual number of cars in the highway zone modeled by a simulation object and the car number limit determined by the safe distance related to the speed limit of 130 Km per hour. If this ratio is greater than one, then its value determines a statistical reduction factor for the car speed, just to ensure distance safety.

This model workload is intrinsically non-homogeneous, given the dynamic workload reassignment to the different simulation objects caused by the cross flow of cars between the different zones with different original flow volumes. This also implies the impossibility to statically determine at simulation startup an optimal assignment of the different simulation objects to threads in order to give rise to an optimal balance in terms of both CPU usage and memory locality on a NUMA machine.

### 5.2.2 Personal Communication System Model

Another model we used is Personal Communication System (PCS), where each simulation object models the evolution of a communication cell. The cell has a given number of channels, and the workload of requests for using these channels for setting up a call determines the workload of the cell. In our model setup, each cell handles 5000 communication channels, thus representing a macro-cell. Each time a call is started (via a proper event), one of the free channels is reserved for it, and a data structure is allocated for keeping information on the ongoing call. Also, for ongoing calls, the data structure that models the channel records the communication power that has been setup. Hence, when a new call request is issued, these values are scanned and used to compute the Signal-to-Interference Ratio (SIR) that determines the amount of power to be setup for the new call, in particular according to the equations presented in [22]. The length of each call is determined by an exponential distribution with mean set to 2 minutes. If the device that started the communication moves to another cell in that interval, then a handoff event occurs on the cell that is left, as well as on the cell that is reached. Also, in the reached cell, the setup of the incoming call is still performed via a free channel, and the communication power is determined on the basis of the evaluated SIR. The movement of devices between cells takes place according to a random waypoint model, and the delay for migrating to a neighbor cell is determined by an exponential distribution with mean set to 5 minutes.

We simulated a square area—a large city area—made of 4096 cells, each one modeled as an hexagon. Hence all the cells, except border cells of the square area, have six neighbors where handoff can take place.

The overall workload of call requests is not uniform over the area, and also changes at runtime. Hence, there is no possibility to determine statically—at simulation startup—what threads should process events for what cells in order to reach a balance in terms of both CPU usage and NUMA locality. In particular, in our simulations we considered a moment of the day where the load of call requests shifts due to the closure of shopping centers or office buildings, so that areas that were initially heavier in call requests become more lightweight, and on the contrary areas (such as for example parts of the coverage area that model external zones with respect to the office area) become more loaded. The heavier-loaded cells have a mean value of the call inter-arrival time that leads to channel utilization of the order of 12% while lightly-loaded cells have a mean inter-arrival time leading to the order of 6% channel utilization. At each point of the simulated time interval, a cell belongs to either the more loaded set or the lightly loaded set with equal probability and the cells that are initially more loaded are not distributed uniformly in the covered area.

## 5.3 Results

In a preliminary analysis for the two real-world models, Highway and PCS, we studied the costs introduced by our solution for managing the replicas of the simulation object state—which require additional machine instructions for their updates when the state primary copy is updated and additional storage for being maintained.

In Figure 4, we report the overhead that is caused by the updates of the replicas of the objects’ states compared to the baseline scenario (no replication) where PARSIR simply runs the non-instrumented application code, and does not support the allocation and management of the memory areas requested by replication. This overhead is determined by the difference in the execution speed, represented in our plots via the ratio of the throughput of events achieved when the replicas of the state are managed and the throughput that is obtained when no replication takes place. By the data, we observe that for the Highway model such an overhead is, at worst, slightly more than 3%, while for the PCS model it is lower than 2%. These values are observed when PARSIR runs with 4 replicas of the state of each object. However, as expected, the overhead appears to be lower when running with a lower number of replicas. In particular, considering the scenario of 2 replicas—which anyhow provides the possibility to improve NUMA locality when redistributing the simulation objects among the worker threads—the overhead for the Highway model decreases to less than 2% while it is even lower than 1% for the PCS model. By these data, and by the common expectation of large improvement of the latency of read operations from the object states when exploiting NUMA locality, we can expect a significant improvement of the execution speed when really exploiting the `memory_switch(...)` service offered by our NUMA-ubiquity solution, in combination with object state replication.

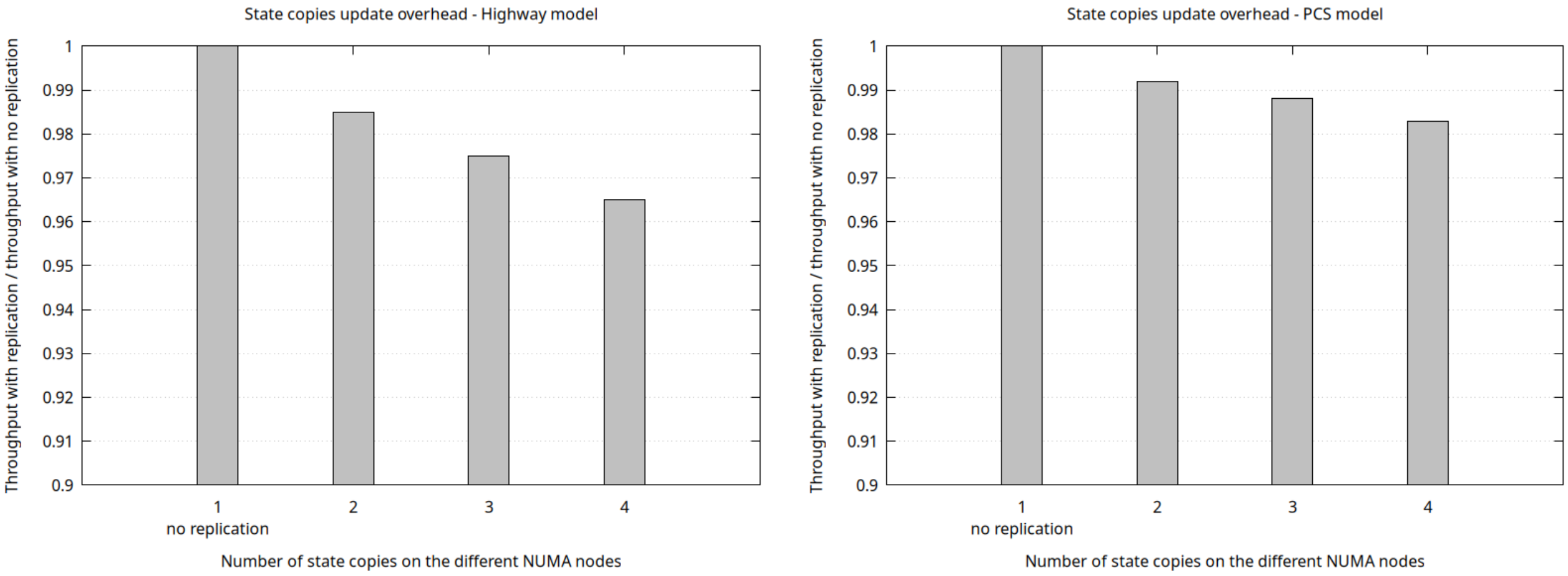

Figure 4: Overhead due to the update of the state replicas (average over 10 runs).

Before entering into the details of such NUMA-ubiquity advantages, we report in Figure 5 data related to the increase of RAM usage when varying the number of replicas of the object state. These results show how replication leads to an increase of RAM usage that, even with 4 replicas, does not exceed 45%. This value is observed for the Highway model, which keeps larger records in the list of cars managed by each simulation object, while the PCS model has no more than 12% increase of RAM usage even with 4 replicas. At the same time we note that replication of the states of the simulation objects—as required by our NUMA-ubiquity solution—does not affect the increase of RAM usage for engine level data structures (like event queues), which is a further support for the expectation of reduced impact on the additional RAM requirements for running models. In relation to this point, we observed that the PARSIR simulation engine keeps the order of $7 \times 10^6$ pending events when running the Highway model, and $4 \times 10^7$ pending events when running the PCS model. At the same time, the actual locality of the operations by threads in the virtual address space is still expected to fall within the state of the simulation objects—as an example because of the full traversal of linked data structures belonging to the state of the simulation object when processing an individual event. This is true also because of the optimizations in the structure of event queues offered by modern simulation engines like PARSIR, which tend to exploit calendar-queue based management of the pending events, in combination with per-simulation object event queues, just for reducing the actual number of event-queue scanned elements (for both insertions and extractions) before any new event is then processed by the application code when control is passed to the simulation object. Hence, the reduced impact on RAM usage, thanks to the avoidance of replicating engine level data structures in our NUMA-ubiquity solution, is not a factor limiting the great potential to provide efficient memory access on NUMA machines just given the definitely higher incidence of accesses to the actual simulation object state.

In order to start focusing on such expected advantages, we report in Figure 6 data related to the percentage of event executions that threads need to carry out accessing NUMA-local (green) vs NUMA-remote (red) simulation objects having the possibility to exploit our `memory_switch(...)` operating system service, in combination with different numbers of object state replicas. Essentially this plot shows how our proposal favors NUMA-locality while processing the simulation model. Clearly, the configuration with no replication (single state copy of the simulation object) is the one where PARSIR simply runs its native NUMA-management algorithm, where any thread tries with higher priority to acquire objects that are located on its same NUMA-node (see Section 4), and processes all their events standing on the current simulation windows (whose size corresponds to the model lookahead) before synchronizing in a barrier with the other threads. This already represents a NUMA-improved scenario for comparing our NUMA-ubiquity solution. At the same time, the configurations with replication degree set to 2, or to a larger value, represent scenarios where any thread, with higher priority, acquires objects that have at least one replica on the local NUMA-node where the thread is running and, if needed, the `memory_switch(...)` service is used in order to enable the thread to run the events of that simulation object standing in the current window with no additional read-access cost while actually exploiting NUMA locality.

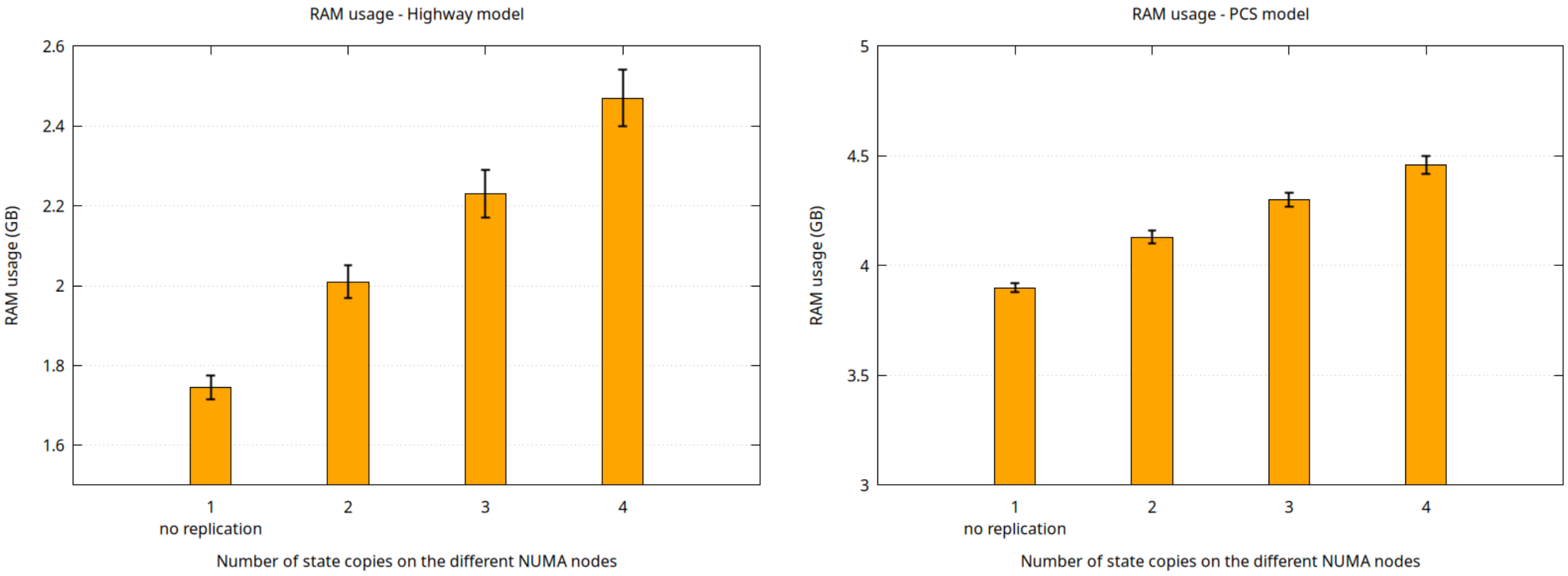

Figure 5: Memory (RAM) consumption due to the state replicas (average/error-bar over 10 samples).

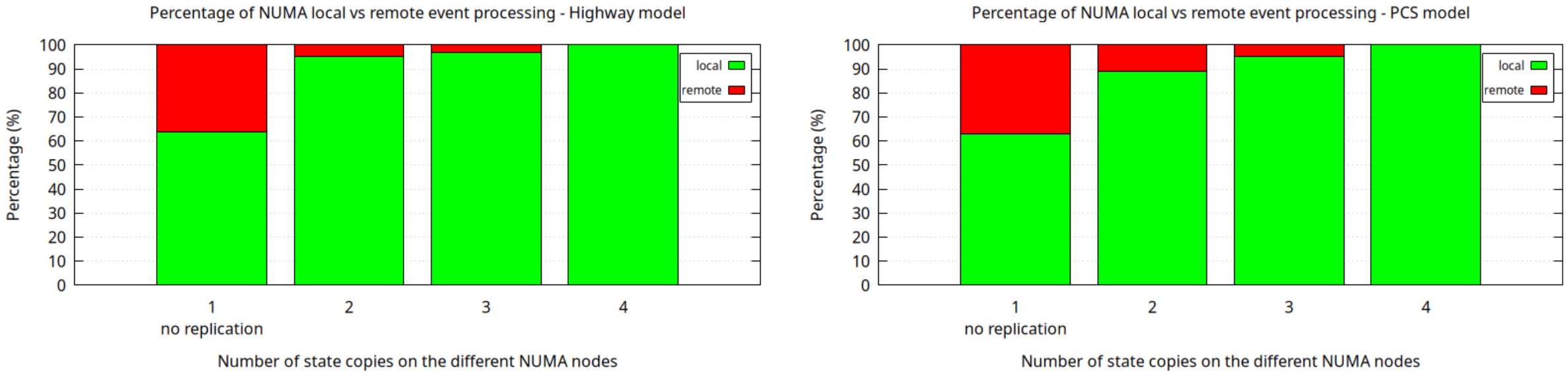

Figure 6: Percentage of executions from local to remote NUMA-nodes (average over 10 samples).

By the results we see how for both the Highway model and the PCS model, the configuration with no replication does not allow more than 62/63% NUMA-local processing of the events destined to the simulation objects. At the same time, as soon as at least one replica of the simulation object state is available, the NUMA-local processing activity—as also supported by the `memory_switch(...)` service—increases to 95% for the Highway model, and to about 90% for the PCS model. Clearly, such NUMA-locality further grows when running with a larger number of replicas of the simulation object state, reaching 100% with 4 replicas (recall that the underlying machine has 4 NUMA-nodes).

The final effect of NUMA-ubiquity, in terms of delivered performance, is shown in Figure 7, where we report the variation of the event throughput when varying the number of replicas of the state of the simulation objects. As mentioned before, the bar with no replication (single state copy) represents an already improved NUMA-management scenario, offered natively by PARSIR. At the same time, the other bars—with replication set to 2 or a larger value—represent what our NUMA-ubiquity solution provides, in particular in terms of execution speed. For completeness of the analysis, we also report the execution speed that has been observed when switching off the native NUMA-optimized management offered by PARSIR—this has been done by simply removing the prioritized attempt by PARSIR threads to pick for processing simulation objects that are hosted in the same NUMA-node where the thread is running. Such curve, named ”no NUMA awareness” is therefore representative of the performance achievable by running on top of Linux when having the classical `numad` service—which was active in our runs—as the unique baseline used for the management of the applications. It is therefore an additional reference for assessing the relevance of proposals oriented to favoring NUMA-locality, like our ubiquity solution. Additionally, we also report the execution speed that is achieved in the scenario where our `memory_switch(...)` system call, when invoked, does not really lead to a change in the memory view that is offered to a thread when it picks the identity of a simulation object whose primary state copy is located on a remote NUMA-node. Rather, the system call simply traverses the page table up to the identification of the PDE entries to be switched (which are anyhow left unchanged), and invalidates the TLB on the local CPU where the thread that issues the system call is running—the label used for this curve is ”TLB invalidation”. This configuration allows us to evaluate an additional part of the overhead caused by NUMA-ubiquity, in particular, when it is not really exploited—in fact avoiding the switch of the thread memory view does not provide any advantage in terms of locality in the access to the object state. Essentially, such curve represents the overhead for the simple usage of the system call plus its side effects on the hardware.

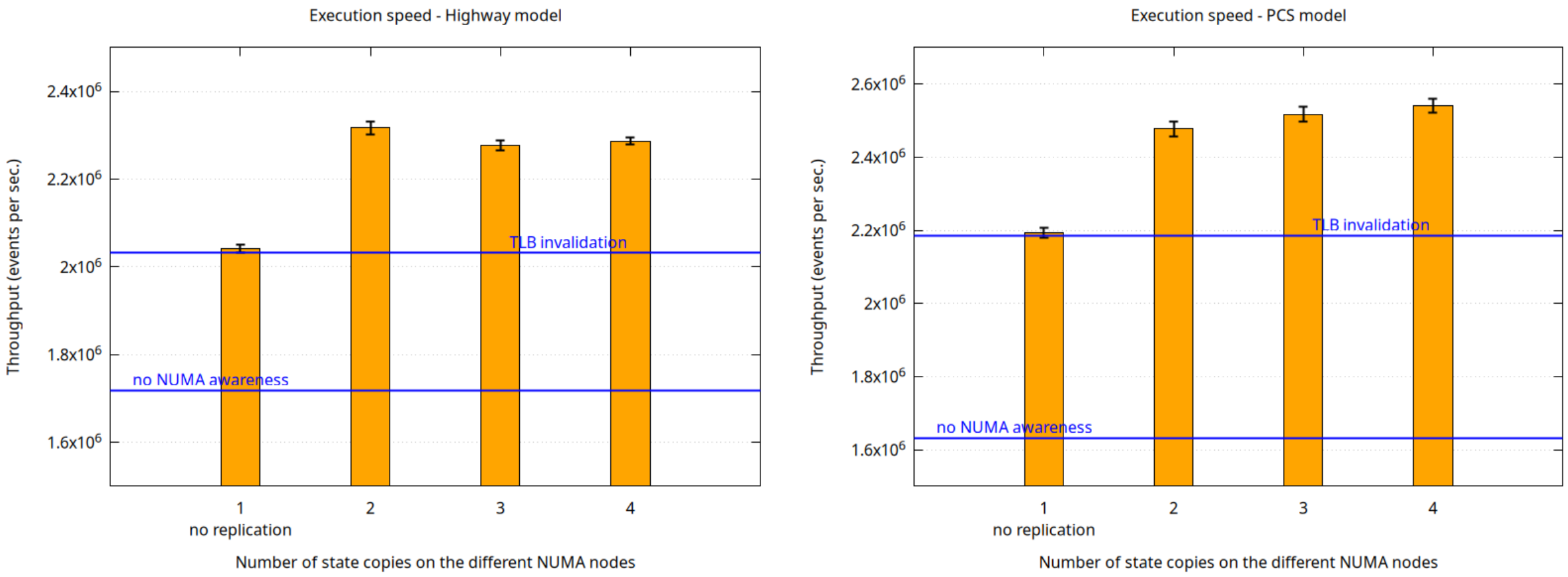

Figure 7: Simulation execution speed (average/error-bar over 10 samples).

By the data, we observe how the actual usage of NUMA-specific optimizations plays a relevant role in the improvement of performance, as illustrated by the definitely lower throughput of the ”no NUMA awareness” reference configuration. In fact, the native NUMA optimization offered by PARSIR already leads to the order of 18% improvement for the Highway model and 35% improvement for the PCS model. At the same time, when our NUMA-ubiquity solution is exploited—namely, when at least 2 object state replicas are used—the final gain over the ”no NUMA awareness” reference configuration becomes 36% for the Highway model and 55% for the PCS model. At the same time, the improvement by NUMA ubiquity over the already NUMA-optimized configuration relying on single state copy is of the order of up to 15% for both the Highway and the PCS models. Such maximal improvement is achieved for the Highway model with 2 replicas and for the PCS model with 4 replicas. This behavior matches with the reduced incidence of the overhead with larger number of replicas observed for the PCS model (see Figure 4). In any case, the performance gain offered for both the models does not vary in a relevant manner when changing the number of simulation-object state replicas. Finally, the plot ”TLB invalidation” shows how the costs for running the `memory_switch(...)` system call—while not leading it to real benefits via NUMA ubiquity—are essentially negligible, since the delivered performance is essentially quite close to the one achieved with the native NUMA-optimized management offered by PARSIR (i.e., the single state copy case).

# 6 Conclusions

The ever growing computing power offered by shared-memory multiprocessor machines requires innovative solutions for enabling its effective exploitation. One core aspect characterizing these machines is NUMA (Non-Uniform-Memory-Access), which is used for guaranteeing scalability of memory accesses across the chipset. In such a context, software applications, like modern simulation engines for PDES (Parallel Discrete Event Simulation) need to offer mechanisms for tackling the costs associated with thread accesses to remote NUMA-nodes in scenarios where a static assignment of simulation objects to different NUMA-nodes cannot lead to real performance optimization. This is the case of non-isotropic variable workloads, which can characterize many real-world simulation models.

In this article we face this problem via an innovative solution based on the ubiquity of the state of any simulation object in the different NUMA-nodes offered by the hardware computing platform. Each thread of the simulation engine has therefore the possibility to always access the NUMA-local copy of the state when an object is assigned to it for event processing. The coherency of the replicas of the state of an object on the different NUMA-nodes is guaranteed transparently via a software instrumentation process. Additionally, our cross-node coherency solution avoids thread-synchronization costs given that its correctness just depends on single-writer ownership, which PDES engines typically supply. At the same time, the possibility to perform read accesses from the local NUMA-node when processing events has no cost related to instrumentation, since we offer an operating system service that can remap logical to physical memory at runtime, in order to enable the original logical memory used for keeping the state of a simulation object to be read from a different (NUMA-local) RAM zone by the thread.

Our solution has been integrated in the open source PARSIR (PARallel SImulation Runner) package, which has been designed for Posix/Linux, and is available to the community. Also, in this article we have reported data for assessing the effectiveness of our NUMA ubiquity proposal in the context of two real-world discrete event simulation models dealing with mobility on highways and telecommunication services.

To the best of our knowledge, the concept of ubiquity has not been exploited before for the optimization of NUMA locality. Therefore, our approach has value not only in the area of PDES, but more broadly, in the general area of parallel computing on shared-memory machines, in particular in contexts where static choices on the optimal assignment of workload to different NUMA-nodes cannot be adopted.